\documentclass[aps,prl,preprint,notitlepage,superscriptaddress,nofootinbib]{revtex4-2}
\usepackage{amsmath,amssymb}
\usepackage{graphicx}
\usepackage{xcolor}
\usepackage{hyperref}
\hypersetup{colorlinks=true,allcolors=blue}

\begin{document}

\title{Jet wakes from late-time asymptotics}

\author{Xin An}
\affiliation{Department of Physics and Astronomy, Ghent University, 9000 Ghent, Belgium}
\author{Micha\l\ Spali\'nski}
\affiliation{National Centre for Nuclear Research, 02-093 Warsaw, Poland}
\affiliation{Physics Department, University of Bia\l ystok, 15-245 Bia\l ystok, Poland}

\date{\today}
\begin{abstract}
We study the response of longitudinally expanding quark-gluon plasma to an energetic parton. The medium is described by M\"uller--Israel--Stewart theory linearized around the Bjorken attractor. We find that at late proper times, the asymptotic jet-induced particular solution is a transseries whose leading term is described by a power law determined by the energy-loss mechanism with exponential corrections that are essential for the jet-wake structure. The asymptotic solution serves as a good approximation to the full numerical results and also shows how the spatial distribution of the wake depends on the characteristic propagation speeds, featuring the transition from the subsonic to the supersonic regime. Our results provide an analytic description of jet wakes in an expanding viscous medium. In particular, we focus on the vorticity channel, whose transition velocity is relatively small and which can serve as an input for the spin polarization observables measured in heavy-ion collision experiments.
\end{abstract}
\maketitle

\vfill
\begingroup
\small\itshape\raggedright
\renewcommand{\baselinestretch}{1}\selectfont
\noindent 13th International Conference on Hard and Electromagnetic Probes of High-Energy Nuclear Collisions (HardProbes2026)\\
21--26 June 2026\\
Nashville, Tennessee, USA\\[8pt]
E-mail: {\upshape \href{mailto:xin.an@ugent.be}{xin.an@ugent.be}, \href{mailto:michal.spalinski@ncbj.gov.pl}{michal.spalinski@ncbj.gov.pl}}\par
\endgroup
\clearpage

\section{Jets with attractors}

The interaction of high-energy jets with the quark-gluon plasma (QGP) serves as a hard probe of quantum chromodynamics (QCD) under extreme conditions, offering insights into energy-loss mechanisms, collective flow, fluid transport properties, and far-from-equilibrium dynamics~\cite{WangWiedemann2026}. While significant progress has been made in modeling jet-medium interactions in static or near-equilibrium plasmas~\cite{ConicalFlow,JetWakeBjorken,Kurkela2026}, the role of nonhydrodynamic modes in the jet-induced wake in a rapidly expanding QGP remains an open question. For Bjorken flow, a hydrodynamic attractor organizes the evolution of the
background~\cite{Heller2015}, while transverse perturbations can still excite
transient modes~\cite{An2024}. We extend this perturbation framework to incorporate a
moving source. Our aim is to connect the late-time asymptotic solution to the wake
of a jet switched on at a finite time.

We describe the background
using conformal M\"uller--Israel--Stewart (MIS) theory~\cite{IsraelStewart1979},
\begin{equation}
 \nabla_\nu T^{\mu\nu}=0,\qquad
 \tau_\pi\dot\pi^{\mu\nu}
 =-\left(1+\frac43\tau_\pi\nabla\!\cdot u\right)\pi^{\mu\nu}
   +\pi_{\rm NS}^{\mu\nu}.
 \label{eq:MIS}
\end{equation}
The first equation expresses energy-momentum conservation, with
$T^{\mu\nu}=(\varepsilon+p)u^\mu u^\nu+p g^{\mu\nu}+\pi^{\mu\nu}$,
where $\varepsilon$ is the local energy density, $p$ the equilibrium pressure,
$u^\mu$ the fluid four-velocity.
The second equation governs the evolution of the shear stress
$\pi^{\mu\nu}$ along the fluid flow (the dot denotes the transverse
projection of the comoving derivative), with relaxation time $\tau_\pi$ and
Navier--Stokes value $\pi_{\rm NS}^{\mu\nu}=-2\eta\sigma^{\mu\nu}$, where
$\sigma^{\mu\nu}$ is the shear tensor and $\eta$ the shear viscosity.
For a conformal fluid, $p=\varepsilon/3$.
In terms of the local temperature $T$, we use $\varepsilon=C_eT^4$,
$\eta=4C_eC_\eta T^3/3$ and $\tau_\pi=C_\tau/T$, where $C_e$ fixes the
equation of state and $C_\eta$ and $C_\tau$ are dimensionless transport
coefficients. The energy scale $\Lambda$ fixes the normalization of the
late-time Bjorken temperature, $T(\tau)\sim\Lambda(\Lambda\tau)^{-1/3}$.

To study how the expanding medium responds to a jet, we model the energy
and momentum deposited by a parton with a source
\begin{equation}
 \nabla_\nu\delta T^{\mu\nu}=J^\mu,\qquad
 J^\mu=(1,\boldsymbol v)\frac{\hat e(\tau)}{\tau}
 n_s\!\left(\boldsymbol x-\boldsymbol x_s(\tau)\right)\Theta(\tau-\tau_0),
 \quad \boldsymbol x_s(\tau)=\boldsymbol x_0+\boldsymbol v(\tau-\tau_0).
 \label{eq:source}
\end{equation}
Here $\delta T^{\mu\nu}$ is the perturbation of the stress tensor at transverse
position $\boldsymbol x$. The parton starts depositing energy at time $\tau_0$
and position $\boldsymbol x_0$. We neglect deflection and deceleration, so the trajectory
$\boldsymbol x_s(\tau)$ has constant transverse velocity $\boldsymbol v$. The normalized transverse deposition profile
$n_s$ is a two-dimensional density distribution (and a delta function for a point source).
We parameterize the energy-loss rate $\hat e$ as
\begin{equation}
 \hat e(\tau)=\kappa(\tau T)^zT^2
 \simeq\kappa(\Lambda\tau)^{2(z-1)/3}\Lambda^2.
 \label{eq:loss}
\end{equation}
Here $\kappa$ sets the strength of the jet-medium interaction, and $z$ controls its
path-length and temperature dependence~\cite{Betz:2014cza}.

After a two-dimensional Fourier transform in the transverse directions, the linearized MIS equations become a system of coupled inhomogeneous 
ordinary differential equations in $\tau$ which express the  dynamics in the plane transverse to the collision axis.  We organize the physical
perturbations as
\begin{equation}
 \Phi=(\delta T,\delta\theta,\delta\omega,\delta\pi_{11},\delta\pi_{22},\delta\pi_{12}),\qquad
 \delta\theta=ik_i\delta u^i,\qquad
 \delta\omega=i\epsilon_{ij}k^i\delta u^j.
 \label{eq:variables}
\end{equation}
The indices $i,j=1,2$ run over the transverse plane, and
$\epsilon_{12}=1$. Here $\delta\theta$ is the transverse velocity divergence,
$\delta\omega\equiv\delta\omega_3$ is the longitudinal component of vorticity,
and $\boldsymbol k$ is the transverse wave vector. The linearized system takes the form
\begin{equation}
 \partial_\tau\Phi(\tau,\boldsymbol k)
 =\boldsymbol M(\tau,\boldsymbol k)\Phi(\tau,\boldsymbol k)
 +\boldsymbol S(\tau,\boldsymbol k),
 \label{eq:system}
\end{equation}
whose explicit expressions are presented in Ref.~\cite{An2026}. In the symbolic expression \eqref{eq:system}, $\boldsymbol M$ is fixed by the evolving background and $\boldsymbol S$
is obtained from the source in Eq.~\eqref{eq:source}. 
The homogeneous solution contains exponentially damped modes~\cite{An2024}. While the jet
remains active, the leading particular response has a power-law envelope
whose exponent depends on $z$.

\begin{figure}[tbp]
\centering
\begingroup
\setlength{\abovecaptionskip}{-1pt} 
\includegraphics[width=0.5\columnwidth]{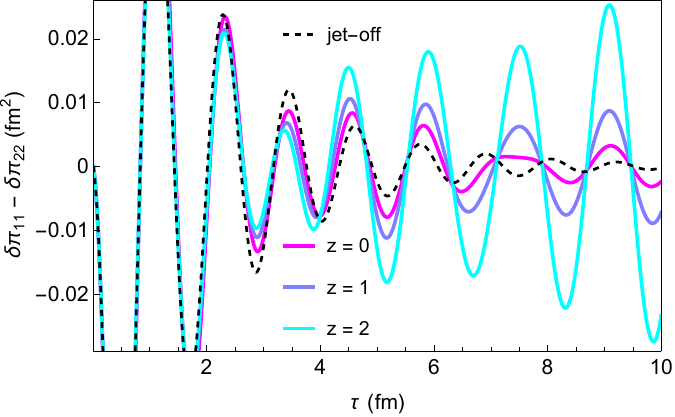}
\vspace{5pt}
 \caption{Transverse shear-stress difference (normalized by $\varepsilon$) at $k=6\,{\rm fm}^{-1}$ for
 three energy-loss exponents $z$, compared with the jet-off evolution
 (dashed). The initial stress difference is zero in all curves.}
 \label{fig:dpi}
\endgroup
\end{figure}

Figure~\ref{fig:dpi} illustrates the effect of continued energy and momentum
deposition on a shear-stress mode, which describes the anisotropy in the transverse plane. 
 In the case without the jet (``jet-off''),   oscillations decay rapidly as the system evolves; with the jet  (``jet-on''), the source sustains or even amplifies the stress anisotropy, driving the system back into the far-from-equilibrium regime. Among the energy-loss
models featured in Fig.~\ref{fig:dpi}, the case of $z=2$, which corresponds to the energy loss from light quark in the strongly-coupled plasma, gives the largest late-time oscillations.

\section{Asymptotics in Fourier space}
The particular solutions of Eq.~\eqref{eq:system} can be constructed by the standard Wronskian method based on the homogeneous solutions found in Ref.~\cite{An2024}. Here we focus on vorticity $\delta\omega$ as an interesting example. It remains relatively simple compared to other channels yet contains essential ingredients for the study of jets using late-time asymptotics.

For each Fourier mode, the Bjorken background is invariant under reflection
about the wave-vector $\boldsymbol k$ direction in the transverse plane. Temperature and
velocity parallel to the wave vector are even under this reflection, while
the transverse velocity and its associated shear stress are odd.
The linearized equations cannot mix the two sectors with different parities so they decouple. The equation for vorticity describes the transverse sector and has the form:
\begin{equation}
 [\partial_\tau^2+B_\omega(\tau)\partial_\tau+C_\omega(\tau,k)]\,
 \delta\omega(\tau,\boldsymbol k)
 =[\partial_\tau+H_\omega(\tau)]S_\omega(\tau,\boldsymbol k),
 \label{eq:omega-ode}
\end{equation}
where $B_\omega$, $C_\omega$, and $H_\omega$ are
background-dependent coefficients. The source
$S_\omega$
is the corresponding vorticity component of $\boldsymbol S$ in Eq.~\eqref{eq:system}.

The particular solution of Eq.~\eqref{eq:omega-ode} is
\begin{equation}
\delta\omega_p(\tau,\boldsymbol k)=
 \int_{\tau_0}^{\tau} dt\,
 G_\omega(\tau,t;\boldsymbol k)
 [\partial_t+H_\omega(t)]S_\omega(t,\boldsymbol k),
 \label{eq:domega_integral}
\end{equation}
where $G_\omega$ is the retarded Green function of Eq.~\eqref{eq:omega-ode} from emission at $t$ to observation at $\tau$, determined by the operator on the r.h.s. of Eq.~\eqref{eq:omega-ode}. At late times, we retain only the leading contributions to the coefficients: $B_\omega\sim H_\omega\sim 2\gamma= T/C_\tau$ where $\gamma$ is the damping rate, and $C_\omega\sim\alpha^2k^2$ where
$\alpha=\sqrt{C_\eta/C_\tau}$. When the background and the source coefficients vary little over the interval
that contributes appreciably to the response in Eq.~\eqref{eq:domega_integral}, we hold them at their
values at the observation time $\tau$. In this approximation,
$\gamma$ is effectively frozen, while the moving-source phase and switch-on step retain
their time dependence.
The source derivative in Eq.~\eqref{eq:omega-ode} then generates an
impulse at $\tau_0$. Thus the jet-induced vorticity starts from zero, but
its initial slope is set by the source in the first-order
equation for momentum.

For a source moving at constant velocity, with $\Omega=\boldsymbol v\cdot\boldsymbol k$, the
resulting vorticity is
\begin{align}
 \delta\omega_p(\tau,\boldsymbol k)\propto{}
 \mathcal N(\tau)\,
 \epsilon_{ij}\,ik_i v_j\,
 n_s(\boldsymbol k)e^{-i\boldsymbol k\cdot\boldsymbol x_s(\tau)}
 \sum_{\epsilon=\pm1}
 \left(1-\frac{i\epsilon\gamma}{\nu_k}\right)
 \frac{1-e^{[-\gamma+i(\Omega+\epsilon\nu_k)](\tau-\tau_0)}}
      {\gamma-i(\Omega+\epsilon\nu_k)},\nonumber\\
 \gamma={}\frac{\Lambda}{2C_\tau(\Lambda\tau)^{1/3}},
 \qquad \nu_k^2=\alpha^2k^2-\gamma^2 .
 \label{eq:closed-vorticity}
\end{align}
Here $\mathcal N(\tau)\sim\hat e(\tau)/T(\tau)$
is a time-dependent overall factor,
and $\epsilon=\pm1$ labels the branches with frequency $\pm\nu_k$ in the
underdamped regime.
The response is zero for $\tau<\tau_0$. At fixed nonresonant $\boldsymbol k$, the endpoint waves are exponentially
attenuated as $\tau$ increases. The leading driven term in
Eq.~\eqref{eq:closed-vorticity} then reduces to the steady response
proportional to $\Omega/(\alpha^2k^2-\Omega^2)$.
This steady limit need not vanish outside the region reachable since
$\tau_0$. 
It is therefore crucial that the endpoint term involves a contribution from the nonhydrodynamic mode which is necessary to ensure the causality of the result. Expanding the steady and endpoint terms separately is not uniform near
$\Omega=\pm\alpha k$, so when we calculate the Fourier transform back to position space 
we keep the full expression in Eq.~\eqref{eq:closed-vorticity}.

\begin{figure}[tbp]
 \centering
 \includegraphics[width=0.8\linewidth]{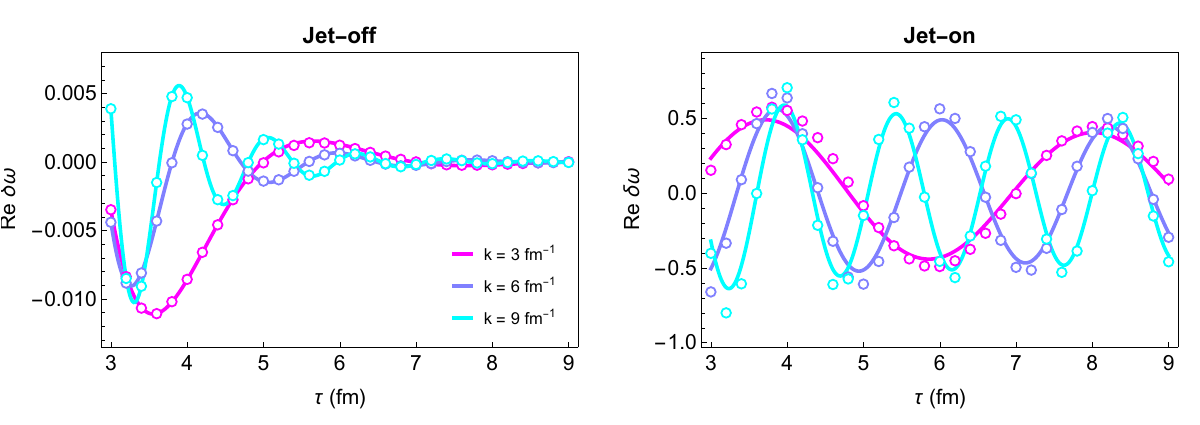}
\caption{The vorticity for different values of $k$.
 Circles show direct simulation of Eq.~\eqref{eq:system}. The ``jet-off'' fit (left)
 supplies the same homogeneous amplitudes used with
 Eq.~\eqref{eq:closed-vorticity} for the ``jet-on'' fit (right).}
 \label{fig:omega-fit}
\end{figure}

In Fig.~\ref{fig:omega-fit} we compare the asymptotic solution of 
Eq.~\eqref{eq:closed-vorticity} with numerical solutions for the case of $z=0$.
The homogeneous solution decays rapidly, as seen in the left panel (``jet-off''). In the ``jet-on'' case, the ongoing source sustains the response.
For each wave number, we fit the two integration constants appearing in the homogeneous solution to the
``jet-off'' evolution and reuse them unchanged in the ``jet-on'' panel.

\section{Jet wake in position space}
\begin{figure}[tbp]
 \centering
 \includegraphics[width=.9\linewidth]{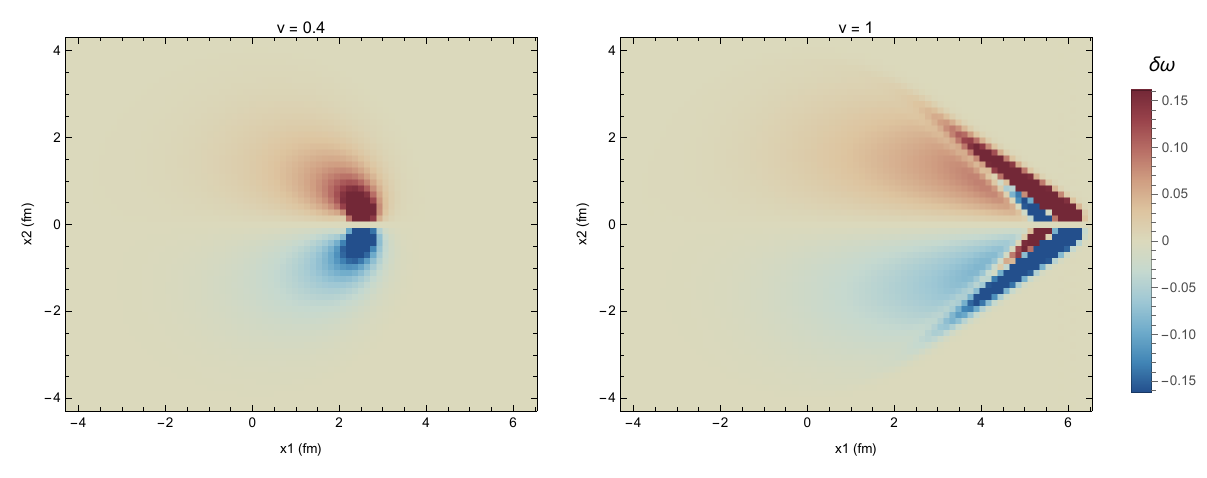}
 \caption{Vorticity in the transverse plane at
 $\tau=6\,\mathrm{fm}$ for the subsonic (left) and supersonic (right) scenarios. The source moves in the positive $x_1$ direction and has
 a transverse Gaussian profile.
 }
 \label{fig:omega-density}
\end{figure}

For a point source and characteristic speed $c$, the wake is restricted to
points reachable by an emission at proper time $t$:
\begin{equation}
 |\boldsymbol x-\boldsymbol x_s(t)|\leq c(\tau-t)
 \quad\text{for}\quad \tau_0\leq t\leq\tau.
 \label{eq:wake-support}
\end{equation}
This region is a disk for $v<c$ and a finite Mach region for
$v>c$. 
Its compact support follows from the finiteness of the emission interval
and propagation speed.
For the transverse sector described by $\delta\omega$, $c=\alpha$; while for the longitudinal sector (relevant for $\delta T$ and $\delta\theta$), $c=c_{\rm MIS}\equiv\sqrt{(1+4\alpha^2)/3}$.
For the transport coefficients of strongly coupled $\mathcal N=4$
supersymmetric Yang--Mills theory used here, $\alpha\simeq0.62$ and
$c_{\rm MIS}\simeq0.92$. Thus a jet with $\alpha<v<c_{\rm MIS}$ is
supercharacteristic only in the vorticity channel.
Figure~\ref{fig:omega-density} shows the inverse 
Fourier
transform of
Eq.~\eqref{eq:closed-vorticity}, that is, the position-space response. Both speeds give lobes of opposite sign
across the trajectory, and the $v=1$ wake exhibits a Mach cone.

The vorticity wake can contribute to the polarization of emitted $\Lambda$
hyperons, motivating a connection to the ring observable, which projects the
polarization onto the normal to the plane defined by the jet axis and the
hyperon momentum~\cite{Serenone2021}. See Ref.~\cite{An2026} for a more detailed discussion.

\section{Conclusion}
We have derived an analytic description of the jet-induced response on the
Bjorken attractor in MIS-like theory, where the shear stress is an independent
dynamical field and its relaxation gives rise to nonhydrodynamic feedback. In the
vorticity channel, our retarded closed-form approximation connects the
late-time power-law response to the wake of a jet switched on at a finite
time. It retains shear attenuation and the switch-on pulse while preserving
the compact causal support of the jet wake. The resulting
vorticity profiles can serve as an input for studying the connection between jet wakes and spin polarization.

\vspace{\baselineskip}
\begin{acknowledgments}

XA is supported by the
European Research Council under the European Union’s EU Horizon 2020 research and innovation program, under Grant No.~101089093. MS is supported by the National Science Centre, Poland, under Grants No.~2021/41/B/ST2/02909 and 2025/59/B/ST2/02995.

\end{acknowledgments}

\end{document}